# Engineering ferromagnetism at (100) $KTaO_3/LaTiO_3$ heterointerfaces via termination control

*Mostafa I. S. Marzouk*[*]

Department of Physics, Faculty of Science, Capital University, Helwan, 11792, Cairo, Egypt

## ABSTRACT

The realization of two-dimensional electron gases (2DEGs) at perovskite oxide heterointerfaces has emerged as a powerful platform for engineering emergent electronic and magnetic phenomena with direct implications for spintronic device applications. Among these systems, the $KTaO_3/LaTiO_3$ heterointerface has attracted considerable attention as a host of orientation- dependent emergent ground states — ferromagnetic ordering at (100)- oriented interfaces and two-dimensional superconductivity at (110) and (111) oriented interfaces — yet the microscopic origin of the ferromagnetic state, its dependence on the $LaTiO_3$ film thickness, and its sensitivity to interfacial termination remain poorly understood and largely unexplored. Here, we present systematic first-principles density functional theory (DFT+U) calculations investigating the structural, electronic, and magnetic properties at the $KTaO_3$ (100)/$LaTiO_3$ heterointerface as a function of $LaTiO_3$ film thickness and interfacial termination. We demonstrate that the ferromagnetic ordering in the $TaO_2$/LaO-terminated system is of intrinsic interfacial origin, governed by a quantitative structure-magnetism relationship in which the thickness-dependent $TiO_6$ octahedral reconstruction controls the Ti 3d on-site charge occupation and exchange splitting. The $TaO_2$/LaO-terminated interface exhibits a strongly spin-polarized metallic state with a spin polarization at $E_F$ of $P(E_F) \approx +70.4\%$ and a near-complete spin-up polarization of the occupied Ti 3d states of Pocc $\approx +99.2\%$. Remarkably, switching the interfacial termination to KO/$TiO_2$ drives a complete reversal of both the spatial character and orbital symmetry of the ferromagnetic ordering — from interface-driven $t_{2g}$ spin-up polarization to interior-driven $e_g$ spin-down polarization — accompanied by a strongly spin-down dominated occupied spectral weight of $P_{occ} \approx -88.4\%$, while the spin polarization at $E_F$ reduces to a nearly vanishing value of $P(E_F) \approx +1.3\%$, indicating that both spin channels contribute approximately equally to the conducting states at this termination. These findings establish interfacial termination as a decisive control parameter for engineering the spatial distribution and spin character of ferromagnetic ordering at $KTaO_3$-based oxide heterointerfaces, opening new avenues toward the realization of termination-controlled spintronic devices based on the atomically precise engineering of $KTaO_3/LaTiO_3$ and perovskite oxide heterointerfaces.

# INTRODUCTION

Perovskite oxide heterointerfaces – particularly those involving strongly correlated electron systems – have attracted considerable and growing interest within the condensed matter physics community over the past two decades. This field gained significant momentum following two landmark discoveries: the realization of high-temperature superconductivity in cuprates in $La_{2-x}Ba_xCuO_4$ and $YBa_2Cu_3O_7$ [1,2], and the subsequent discovery of a two-dimensional electron gas (2DEG) at the interface between the two band insulators $LaAlO_3$ (LAO) and $SrTiO_3$ (STO) by Ohtomo and Hwang [3], which demonstrated that perovskite oxide interfaces can host emergent electronic phenomena including high-electron mobility (~ $10^4$ $cm^2$/V.s) and two- dimensional conduction – properties fundamentally distinct from those of their constituent bulk materials. Approximately a decade after the discovery of 2DEG in STO/LAO interfaces, a new family of 2DEGs was realized at $KTaO_3$ (KTO) -based interfaces [4-6]. These KTO- based 2DEGs exhibit high electron mobility of ~ 250 $cm^2$/V.s at 2 K and ~ 10 $cm^2$/V.s at room temperature, marking it as strong candidate for potential device applications [4].

Beyond the high-mobility 2DEG behavior, $KTaO_3$-based heterointerfaces have been shown to host a rich variety of emergent phenomena such as ferromagnetic ordering which has been reported at the $KTaO_3$ (100)/EuO and $KTaO_3/LaTiO_3$ interfaces [7,8], establishing the $KTaO_3$ (100) surface as a platform for interface-induced magnetism. Additionally, two-dimensional superconductivity has been observed at $KTaO_3$-based interfaces with transition temperatures of $T_c \approx 2$ K [9-13] – nearly one order of magnitude larger than the superconducting transition temperature reported for the LAO/STO heterointerface ($T_c \approx 0.2$ K) – highlighting the superior superconducting properties of $KTaO_3$-based 2DEG systems relative to their $SrTiO_3$-based counterparts.

Notably, recent experimental investigations have established a striking orientation-dependent dichotomy in the physical ground states hosted at $KTaO_3$-based heterointerfaces: while the $KTaO_3$ (110)- and (111)-oriented interfaces have been reported to host two-dimensional superconducting order [7,9,10,13-15], ferromagnetic ordering has been identified at the $KTaO_3$ (100)-oriented interface, where superconductivity is absent [9,14]. This orientation-dependent competition between ferromagnetic and superconducting ground states renders the $KTaO_3$ (100) interface a particularly compelling platform for investigating the interplay between structural symmetry, interfacial termination, and emergent magnetic ordering in strongly correlated oxide heterostructures.

Among these 2DEGs, is the $KTaO_3/LaTiO_3$ heterointerface, which combines two structurally and electronically distinct perovskite oxides: $KTaO_3$ (KTO) – a wide bandgap quantum paraelectric with heavy Ta 5d states – and $LaTiO_3$ (LTO) – a Mott insulator with a partially filled Ti $3d^1$ configuration that adopts a G-type antiferromagnetic ground state in the bulk [6,16-19]. A first-principles investigation was previously conducted[8] to examine the origin of two-dimensional electron gases (2DEGs) at the (100)-, (110)-, and (111)-oriented KTO/LTO heterointerfaces, identifying the $TiO_6$ octahedral tilting as a primary structural mechanism governing the emergence of two-dimensional conduction at these interfaces [8,9]. However, the previous studies were confined to the analysis of the $TiO_6$ octahedral distortions as a function of the spatial inter-layer position away from the $KTaO_3$ substrate for a fixed heterostructure geometry, and did not address the systematic evolution of these structural distortions – nor their consequent effect on the electronic and magnetic properties – as a function of the LTO film thickness, focusing instead primarily on orientation-dependent interface effects on the electronic properties.

In this work, we systematically investigate the LTO film thickness dependence of the emergent structural, electronic, and magnetic properties arising at the (100)-oriented KTO/LTO heterointerface, with particular emphasis on the role of interfacial termination type ($TaO_2$/LaO or KO/$TiO_2$) in governing the spatial distribution and orbital character controlling the induced ferromagnetic ordering.

## COMPUTATIONAL METHODS

The electronic and magnetic calculations were performed from first-principles within the framework of density functional theory (DFT) using the Quantum ESPRESSO package[20], with the exchange-correlation energy treated within the generalized gradient approximation (GGA) in the Perdew-Burke-Ernzerhof (PBE) parametrization [21]. Electron-ion interactions were described using the projector augmented-wave (PAW) method for K, Ti, and O, and the ultrasoft pseudopotential (USPP) formalism for Ta and La [22]. The DFT+U correction was applied to the Ti 3d states using an effective Hubbard parameter of $U_{eff} = 2.3$ eV [8,23] within the Dudarev formulation [24], chosen to reproduce the experimental bandgap of 0.5 eV of orthorhombic LTO [8,23]. The orthorhombic LTO possesses an effective pseudocubic lattice constant of $a_e = \frac{\sqrt{a^2+b^2}}{2} \approx c/2 \approx 3.956$ Å, differing from KTO by 0.8% – rendering the (001)-oriented epitaxial interface structurally feasible. A $\sqrt{2} \times \sqrt{2}$ in-plane reconstruction along the [110] and [1-10] directions was adopted, yielding an in-plane supercell with $a = b = 5.640$ Å that fully accommodates the Pbnm octahedral tilting pattern of LTO. The LTO film was epitaxially strained to the KTO in-plane lattice constant, while the KTO substrate was maintained at its bulk dimensions. The superlattice consisted of a fixed thickness of KTO substrate of 8 f.u. (16 atomic layers), with the bottom most 2 f.u. held fixed at bulk positions to simulate the deep substrate response, and LTO overlayer at various thicknesses of N = 1 to 6 f.u. Two interfacial termination configurations were investigated – $TaO_2$/LaO and KO/$TiO_2$ – to systematically assess the role of termination on the structural, electronic, and magnetic properties of the heterointerface, with a particular focus on the magnetic properties.

The magnetic ground state was determined by comparing the total energies of ferromagnetic (FM) and G-type antiferromagnetic (AFM) spin configurations, with the FM state found to be energetically favorable across all investigated thicknesses[8]. Structural relaxation of the FM configuration was performed using the Broyden-Fletcher-Goldfarb-Shanno (BFGS) algorithm [25,26], with convergence criteria of 1 x $10^{-3}$ Ry/Bohr on the Hellmann-Feynman forces and 1 x $10^{-3}$ Ry on the total energy variation between consecutive ionic steps. The electronic density of states was subsequently computed via a non-self-consistent field (NSCF) calculation on the converged charge density, employing the tetrahedron method for Brillouin zone integration on a Gamma-centered k-point mesh.

## RESULTS AND DISCUSSION

The schematic of crystal structure of the relaxed $TaO_2$/LaO- terminated KTO (001)/LTO (KTO /LTO) superlattices is shown in Fig. 1 using a polyhedral representation model [27,28] of the $TaO_6$ and $TiO_6$ octahedra for LTO film thickness ($t_{LTO}$) of 1 formula unit (f.u.) and 4 f.u. as displayed in Fig. 1a and Fig. 1b, respectively. The built KTO/LTO supercell structure allows the LTO to be grown in a pseudo-cubic structure of a lattice constant $a \cong 3.956$ Å, which is in a good agreement to a previously reported experimental and computational studies [8,9]. The relaxed crystal structure (Figs. 1a and 1b) indicates that the $KTaO_3$(100) substrate mostly preserves its undistorted, untitled $TaO_6$ octahedral network even after structural relaxation. However, at the interface, the KTO substrate tends to force the topmost $TaO_6$ and $TiO_6$ octahedra to tilt allowing the interfacial layers to align, which facilitates the epitaxial growth of the LTO overlayers along KTO (100). This re-alignment of the interfacial layers observed after relaxation, resulted in a significant tilting of ($TaO_6/TiO_6$) octahedra in both KTO/LTO (1 f.u.) and in (4 f.u.) structures. It is worth noting that the re-alignment angle between the $TaO_6$ octahedra with $TiO_6$ octahedra is notably changing by varying the LTO thickness as clearly depicted in the corresponding figures (Fig. 1a and Fig. 1b). The observed distortion in the crystal structure of the KTO and LTO layers could possibly therefore alter the electronic and magnetic properties at the KTO/LTO interface.

The spin-polarized density of states (DOS) of the KTO/LTO heterostructure, computed via the tetrahedron integration method for a representative LTO layer thickness of 4 formula units (f.u.), is shown in Fig. 1c, where the majority (spin-up) and minority (spin-down) spectral contributions are plotted as a function of energy relative to the Fermi level ($E_F$).

The presence of finite spectral weight in the energy window ($E - E_F \approx -2.5$ eV to 0 eV) provides direct evidence for the emergence of a robust metallic phase at the $KTaO_3/LaTiO_3$ interface. This metallization is likely driven by the structural reconstruction of the interfacial $TiO_6$ octahedra, which induces a progressive flattening - i.e., straightening - of the Ti–O–Ti bond angles toward 180°, deviating significantly from their bulk LTO equilibrium values [8].

This geometric distortion is consistent with a Hubbard model interpretation of the observed metallization[29-32]: the progressive straightening of the Ti-O-Ti bond angle is expected to enhance the orbital overlap between neighboring Ti 3d and O 2p states, leading to an increase in the effective electronic hopping integral and a consequent broadening of the Ti 3d bandwidth W. Within this framework, the broadening of W is anticipated to eventually exceed the on-site Coulomb repulsion energy U – satisfying the condition $W > U$ – thereby driving the collapse of the Mott-Hubbard gap of LTO and the emergence of a conducting state near the KTO/LTO interface. This is supported by the finite spectral weight observed at $E_F$ in the computed DOS (Fig. 1c), which provides direct evidence for the interface- driven metal -insulator transition.

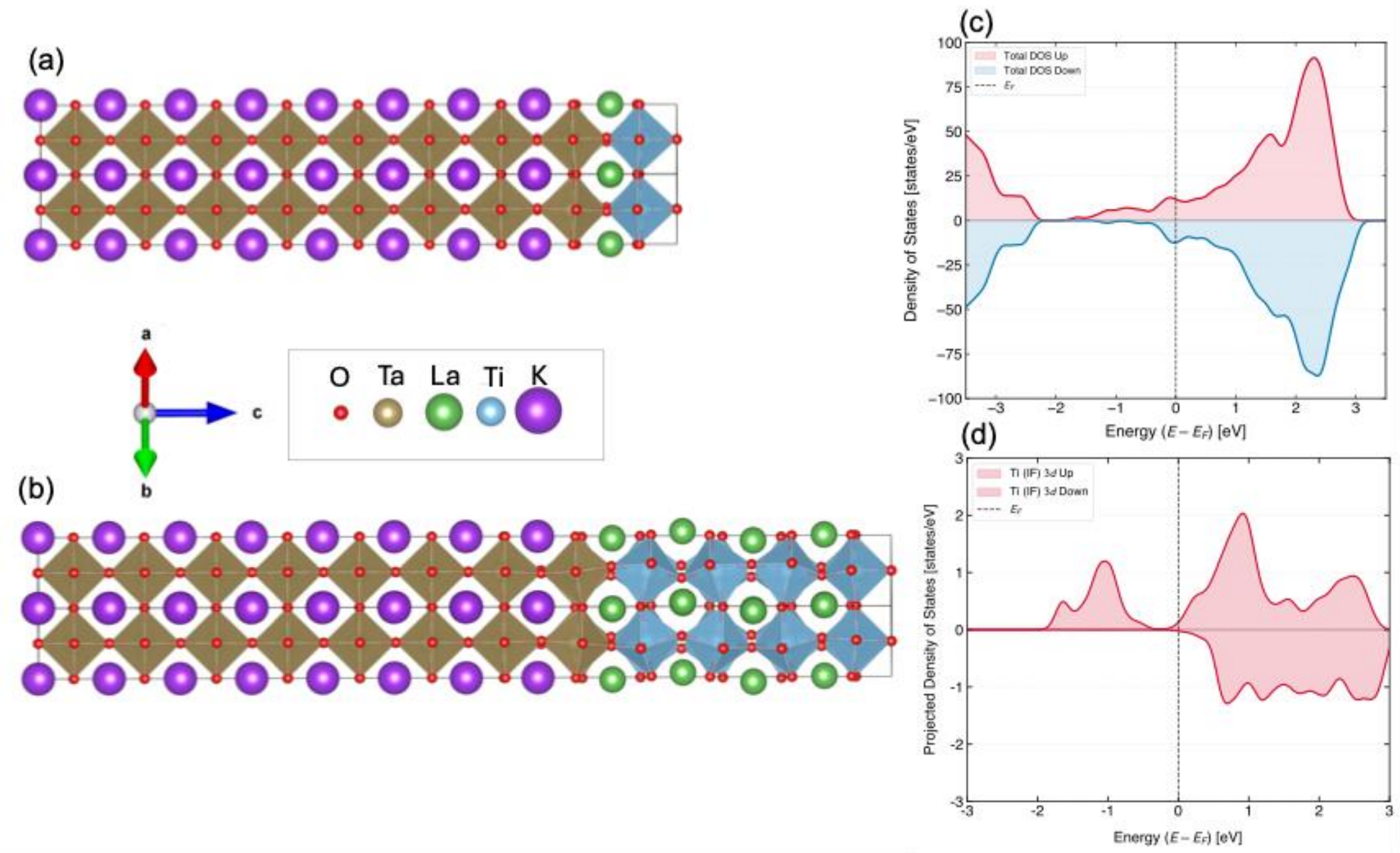

Figure 1. (a) Crystal structure represented by a polyhedral model of the $TaO_2$/LaO-terminated $KTaO_3$ (100)/$LaTiO_3$ relaxed heterointerface at LTO thickness of (a) $t_{LTO}$ = 1 f.u. and (b) $t_{LTO}$ = 4 f.u. In both cases, the $LaTiO_3$ film is grown along the [100] crystallographic direction with the stacking axis oriented along the c-axis of the tetragonal supercell. (c) Spin-polarized total density of states (DOS) of the $KTaO_3$ (100)/$LaTiO_3$ heterostructure for $t_{LTO}$ = 4 f.u., plotted as a function of energy relative to the Fermi level ($E_F$ = 0 eV). (d) Spin-polarized projected density of states (PDOS) resolved onto the Ti 3d manifold of the interfacial Ti atom for the same thickness.

The total DOS of the KTO (100)/LTO heterointerface reveals a spin-symmetric spectral distribution across the majority and minority spin channels, which could be misleadingly interpreted as evidence of a paramagnetic or antiferromagnetically ordered ground state. However, this apparent spin symmetry is not intrinsic to the interfacial electronic structure; rather, it emerges as an artifact of the spectral weight dilution of the spin-polarized Ti 3d states, whose exchange-split contributions are overwhelmed by the spin-degenerate, high-site-symmetry electronic states of the K and Ta sublattices.

To isolate the intrinsic magnetic response of the interfacial active orbitals, the orbital-projected DOS (PDOS) resolved onto the Ti 3d manifold is calculated for the same thickness. The interfacial Ti 3d PDOS exhibits a pronounced spin asymmetry between the majority and minority channels, as illustrated in Fig. 1d. This spin-channel asymmetry in the Ti 3d spectral weight constitutes direct evidence for a net exchange splitting, clearly indicating the emergence of ferromagnetic spin ordering localized at the $TaO_2$/LaO-terminated KTO/LTO heterointerface.

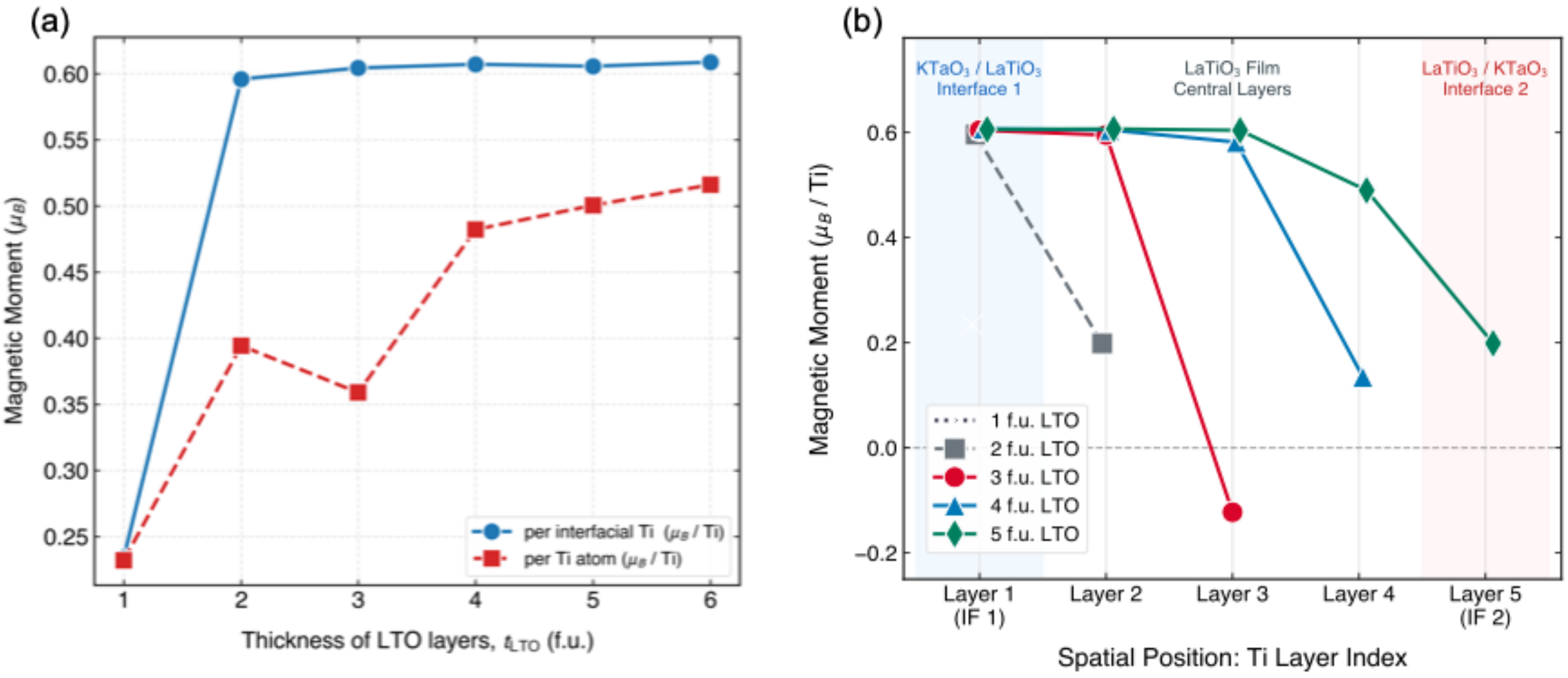

Figure 2. (a) Evolution of the magnetic moment as a function of $LaTiO_3$ film thickness $t_{LTO}$ = 1 to 6 f.u., showing the local magnetic moment per interfacial Ti atom (blue circles) and the thickness-averaged magnetic moment per Ti atom integrated over the entire $LaTiO_3$ film (red squares). (b) Layer-resolved spatial magnetic moment profile of the $TaO_2$/LaO-terminated $KTaO_3$/$LaTiO_3$ heterostructure for selected LTO thicknesses of $t_{LTO}$ = 1, 2, 3, 4, and 5 f.u., plotted as a function of Ti layer index along the stacking direction.

Inspecting the thickness dependence of the magnetic moment is very essential for understanding the magnetic behavior of the 2DEG at the KTO/LTO heterointerface. Thereby, we systematically characterized the magnetic behavior at the KTO/LTO heterointerface as a function of LTO film thickness ($t_{LTO}$). A series of spin-polarized calculations was performed spanning $t_{LTO}$ = 1 to 6 f.u. (approximately 4 Å to 24 Å), deposited on $KTaO_3$ substrate of a fixed thickness 8 f.u. (≈ 32 Å). To simulate the response of the deep bulk substrate, the bottommost 2 f.u. (4 atomic layers) of the KTO substrate were held fixed at their bulk equilibrium positions throughout the structural relaxation, while all remaining substrate and film atoms were free to relax. Fig. 2a presents the evolution of two complementary magnetic quantities as a function of $t_{LTO}$: the local magnetic moment per Ti atom resolved at the interfacial LTO layer only (Interface 1), and the thickness-averaged magnetic moment per Ti atom integrated over the entire LTO film.

At $t_{LTO}$ = 1 f.u., the interfacial Ti layer exhibits a finite magnetic moment of ≈ 0.23 $\mu_B$/Ti, confirming the onset of ferromagnetic spin ordering even at the minimal LTO thickness. Upon increasing $t_{LTO}$ to 2 f.u., the interfacial magnetic moment undergoes a sharp increase, saturating at ≈ 0.60 $\mu_B$ /Ti, a value that remains robust and thickness-independent for all $t_{LTO} \geq 2$ f.u. This rapid saturation demonstrates that the ferromagnetic spin ordering at the interface is an intrinsic interfacial phenomenon, fully established within the first two LTO formula units and insensitive to further LTO film growth.

The thickness-averaged magnetic moment per Ti atom, however, exhibits a distinctly different thickness dependence. Notably, a non-monotonic behavior is observed, with a local minimum at $t_{LTO}$ = 3 f.u., before recovering and increasing monotonically for $t_{LTO} \geq 4$ f.u. This non-monotonic evolution is directly rationalized by the layer-resolved magnetic moment profiles as presented in Fig. 2b.

Fig. 2b reveals that across all investigated thicknesses, the magnetic moment is maximally concentrated at the interfacial Layer 1 (≈ 0.60 $\mu_B$ /Ti), and undergoes a rapid monotonic spatial decay moving away from the interface into the LTO film interior. This spatial decay of the magnetic moment profile provides direct evidence that the ferromagnetic spin ordering in the KTO/LTO system is interface-driven, with the magnetic exchange interaction decaying progressively with distance from the $TaO_2$/LaO interfacial boundary.

Strikingly, at $t_{LTO}$ = 3 f.u., the outermost LTO layer (Layer 3) develops an anomalous negative magnetic moment of $\approx -0.1225$ $\mu_B$/Ti, corresponding to a local reversal of the spin polarization direction. This anomalous behavior is attributed to a competition between the interfacial ferromagnetic exchange interaction and the intrinsic antiferromagnetic character of bulk LTO: at this specific thickness, the outermost layer is sufficiently decoupled from the ferromagnetic interface to partially recover the bulk antiferromagnetic tendency of LTO, resulting in an antiparallel moment alignment. This moment reversal at Layer 3 directly accounts for the reduced thickness-averaged moment observed at $t_{LTO}$ = 3 f.u. in Fig. 2a. Upon increasing $t_{LTO} \geq 4$ f.u., Layer 3 becomes a central layer surrounded by ferromagnetically ordered neighbors, suppressing the antiferromagnetic tendency and restoring a positive moment , consistent with the recovery observed in Fig. 2a.

The thickness-dependent evolution of the interfacial Ti magnetic moment, presented in Fig. 2a, exhibits a non-linear behavior: a sharp enhancement from $\approx 0.23$ $\mu_B$/Ti to $\approx 0.60$ $\mu_B$/Ti upon increasing $t_{LTO}$ from 1 f.u. to 2 f.u., followed by a thickness-independent saturation for all $t_{LTO} \geq 2$ f.u. To identify the microscopic mechanism governing this behavior, we analyze the layer-resolved Löwdin on-site charge occupation of the Ti 3*d* manifold, extracted from our spin-polarized first-principles calculations as shwon in Table I.

The Löwdin analysis reveals that the on-site Ti 3*d* charge occupation at the interfacial layer undergoes a substantial increase of $\Delta Q_{Ti}$ form 1 f.u to 2 f.u. $\approx +0.0885$ electrons upon increasing $t_{LTO}$ from 1 f.u. to 2 f.u. This enhanced charge accumulation at the interfacial Ti site strengthens the local exchange splitting of the Ti 3*d* manifold, driving the interfacial magnetic moment to its saturated value. In contrast, the incremental charge variation between the 2 f.u. and 3 f.u. cases is $\approx -0.0095$ electrons – which is nearly one order of magnitude smaller than $\Delta Q_{Ti}$ form 1 f.u to 2 f.u. – demonstrating that the on-site Ti 3*d* charge occupation at the interfacial layer reaches saturation at $t_{LTO}$ = 2 f.u. Given that the magnitude of the ferromagnetic exchange splitting –and consequently the interfacial magnetic moment – is directly governed by the local Ti 3*d* orbital occupation, the observed saturation of $\Delta Q_{Ti}$ beyond $t_{LTO}$ = 2 f.u. provides a direct and quantitative explanation for the thickness-independent interfacial magnetic moment observed above $t_{LTO}$ = 2 f.u. as shown in Fig. 2a. The results presented in Fig. 1 and Fig. 2 and quantitatively corroborated by the Löwdin charge analysis of Table I, establish unambiguously that the ferromagnetic ordering at the $TaO_2$/LaO-terminated KTO/LTO heterointerface is of intrinsic interfacial origin.

Table I. Interfacial Ti Charge Evolution (Layer 1 only)

| **Thickness, $t_{LTO}$ (f.u.)** | **Charge at IF1 layer (electrons)** | **Delta Q vs previous (electrons)** |
| --- | --- | --- |
| **1** | 8.3339 | --- |
| **2** | 8.4224 | +0.0885 |
| **3** | 8.4129 | -0.0095 |
| **4** | 8.4117 | -0.0012 |

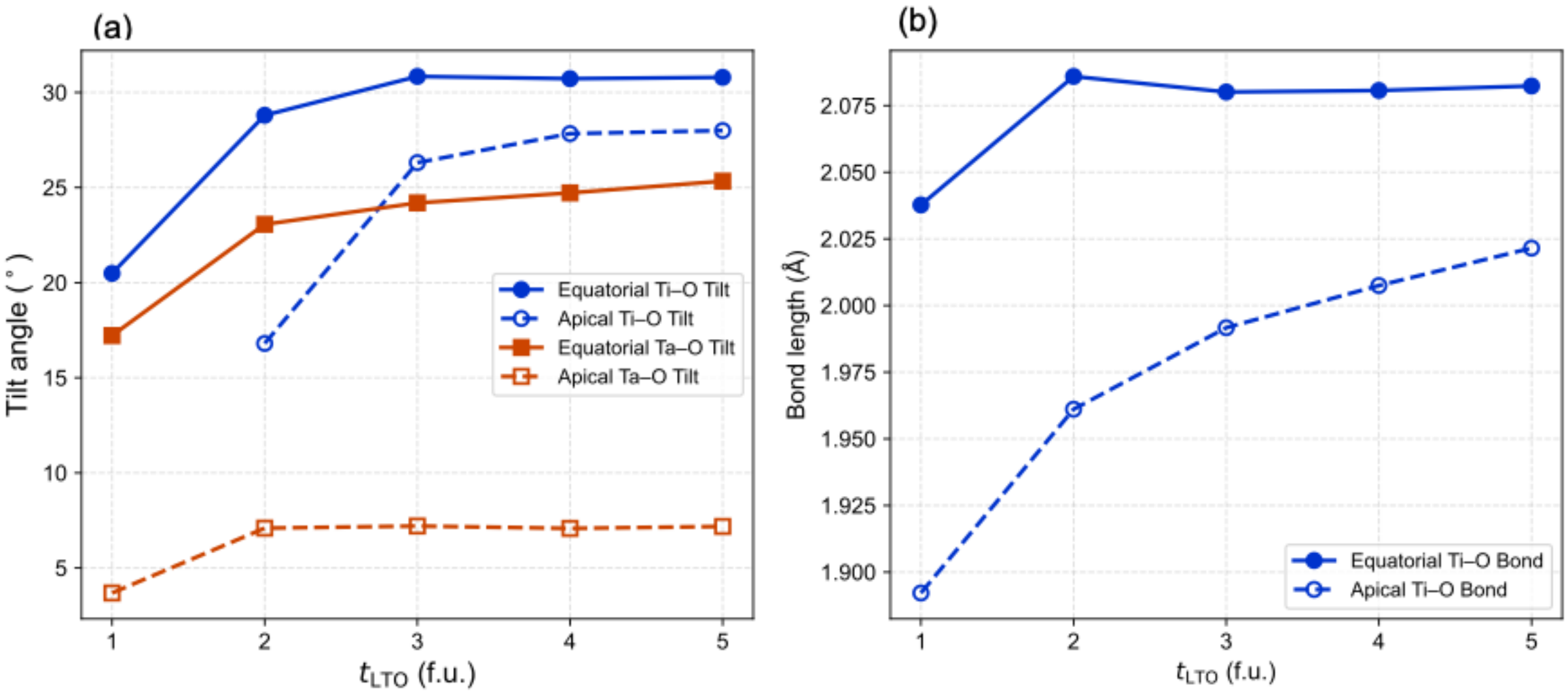

Figure 3. (a) Equatorial and apical Ti–O–Ti bond tilt angles (blue) and Ta–O–Ti bond tilt angles (red), defined as the deviation from the ideal 180° bond angle, plotted as a function of $LaTiO_3$ film thickness $t_{LTO}$. (b) Equatorial and apical Ti–O bond lengths as a function of $t_{LTO}$, extracted from the fully relaxed heterostructure configurations.

To understand the correlations of the structural distortions underpinning the thickness-dependent magnetic behavior, we investigate the structural properties at the $TaO_2$/LaO-terminated KTO (100)/LTO heterointerface, the evolution of the Ti–O–Ti bond angles and Ti–O bond lengths of the interfacial LTO layers were systematically extracted from the fully relaxed structural configurations as a function of $t_{LTO}$ (Fig. 3).

Fig. 3a reveals that both the apical and equatorial Ti–O–Ti tilt angles – defined as the deviation from the ideal 180° bond angle – exhibit a non-linear thickness dependence, characterized by a sharp increase at low $t_{LTO}$ followed by a saturation beyond $t_{LTO} = 3$ f.u. The apical Ti–O–Ti tilt saturates at ≈ 28°, approaching the bulk LTO reference value of ≈ 26°, while the equatorial Ti–O–Ti tilt saturates at ≈ 30.5°. Notably, the Ta–O–Ta tilt angles at the KTO side of the interface remain comparatively small and thickness-independent beyond $t_{LTO} = 2$ f.u., confirming that the structural reconstruction is predominantly confined to the LTO side of the interface. The concurrent saturation of the Ti–O–Ti tilt angles and the interfacial Ti magnetic moment as a function of $t_{LTO}$ – both stabilizing beyond $t_{LTO}$ = 2–3 f.u. – establishes a direct structure–magnetism correlation at the KTO/LTO heterointerface.

The physical mechanism underlying this correlation is as follows: the progressive increase of the Ti–O–Ti tilt angle as function of $t_{LTO}$ modifies the Ti 3*d* – O 2*p* orbital overlap integral, thereby tuning the effective electronic hopping parameter t and consequently the local exchange splitting of the Ti 3*d* manifold. The saturation of the Ti-O octahedral tilt angle beyond $t_{LTO}$ = 3 f.u. leads to a stabilization of the Ti 3*d* orbital occupation – as directly evidenced by the Löwdin on-site charge analysis (Table 1) – which in turn governs the saturation of the interfacial ferromagnetic exchange splitting. This establishes a quantitative causal relationship in which the structural reconstruction of the interfacial $TiO_6$ octahedra drives the charge redistribution at the Ti 3*d* manifold, which subsequently governs the emergence and saturation of the interfacial ferromagnetic ordering at the $TaO_2$/LaO-terminated KTO/LTO heterointerface.

The equatorial Ti–O bond length (Fig. 3b) follows a similar saturation trend, stabilizing at ≈ 2.080 Å beyond $t_{LTO}$ = 2 f.u., consistent with the concurrent saturation of the equatorial tilt angle and the interfacial magnetic moment. In contrast, the apical Ti–O bond length exhibits a distinctly different thickness dependence: it increases monotonically and does not saturate within the investigated thickness range up to $t_{LTO}$ = 5 f.u. This progressive elongation of the apical Ti–O bond with increasing $t_{LTO}$ is a characteristic signature of epitaxial strain relaxation – the LTO film gradually relieves the biaxial strain imposed by the KTO substrate and evolves toward its bulk equilibrium geometry as the film thickness increases.

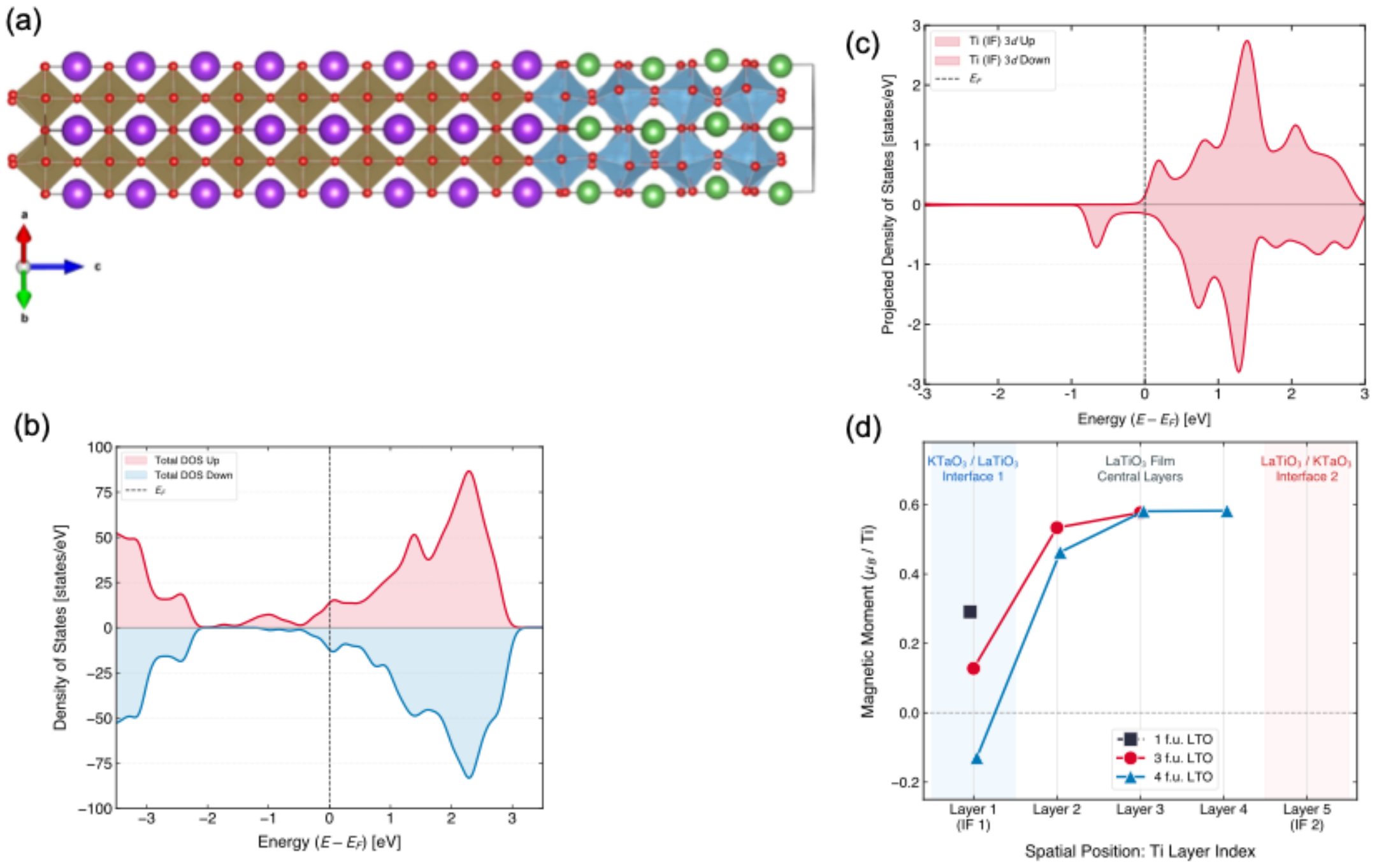

Figure 4. (a) Crystal structure represented by a polyhedral model of the KO/$TiO_2$-terminated $KTaO_3$ (100)/$LaTiO_3$ relaxed heterointerface for a representative LTO thickness of $t_{LTO}$ = 4 f.u. (b) Spin-polarized total density of states (DOS) of the KO/$TiO_2$-terminated $KTaO_3$ (100)/$LaTiO_3$ heterostructure for $t_{LTO}$ = 4 f.u., plotted as a function of energy relative to the Fermi level ($E_F$ = 0 eV). (c) Spin-polarized projected density of states (PDOS) resolved onto the Ti 3d manifold of the interfacial Ti atom for the same thickness. (d) Layer-resolved spatial magnetic moment

profile of the $KO/TiO_2$-terminated $KTaO_3/LaTiO_3$ heterostructure for selected LTO thicknesses of $t_{LTO}$ = 1, 3, and 4 f.u., plotted as a function of Ti layer index along the stacking direction.

To further elucidate the role of interfacial termination on the structural, electronic, and magnetic properties of the KTO (100)/LTO heterointerface, an alternative interfacial termination was constructed and investigated. Specifically, a $KO/TiO_2$-terminated KTO (100)/LTO heterostructure was built and fully relaxed, in contrast to the previously investigated $TaO_2/LaO$-terminated interface. The atomic structure of the $KO/TiO_2$-terminated KTO (100)/LTO heterostructure for a representative LTO thickness of a representative $t_{LTO}$ = 4 f.u. is shown in Fig. 4a, the LTO film is grown along [100] crystallographic direction with the stacking axis oriented along c- axis of the tetragonal supercell. Fig. 4b illustrates the spin-polarized DOS of the $KO/TiO_2$-terminated KTO (100)/LTO (4 f.u.) heterostructure which shows a non-zero spectral weight at the Fermi level for both spin channels confirming the emergence of a metallic ground state at the $KO/TiO_2$-terminated KTO/LTO interface.

The total DOS of the $KO/TiO_2$-terminated KTO/LTO heterostructure exhibits an apparently spin-symmetric spectral weight distribution across the majority and minority spin channels. To isolate the intrinsic magnetic response of the interfacial active orbitals, the spin-polarized PDOS resolved onto the Ti 3*d* manifold was calculated for the same LTO thickness. The Ti 3d PDOS reveals a pronounced asymmetry between the majority and minority spin channels, as illustrated in Fig. 4c. The occupied states ($E - E_F < 0$ eV) are strongly dominated by the spin-down channel, with an integrated spin polarization of Pocc ≈ −88.4%, while the spin polarization at $E_F$ is nearly vanishing at $P(E_F)$ ≈ +1.3% — indicating that both spin channels contribute approximately equally to the conducting states at this termination. This spin-channel asymmetry in the Ti 3d spectral weight, with spin-down dominating the occupied states and a reversal of spin character approaching $E_F$, constitutes direct evidence for the emergence of a ferromagnetic ground state at the $KO/TiO_2$-terminated KTO/LTO heterointerface.

Fig. 4d shows the layer-resolved spatial magnetic moment profile of the $KO/TiO_2$-terminated KTO/LTO heterostructure at $t_{LTO}$ = 1, 3, and 4 f.u. Unlike to the $TaO_2/LaO$-terminated interface – where the magnetic moment is maximally concentrated at the interfacial Layer 1 and decays monotonically into the LTO interior – the $KO/TiO_2$-terminated interface exhibits a fundamentally distinct spatial magnetic profile: the magnetic moment is suppressed at the interfacial Ti layer (Layer 1), reaching only ≈ +0.13 $\mu_B$/Ti at $t_{LTO}$ = 3 f.u. and reversing to ≈ −0.17 $\mu_B$/Ti at $t_{LTO}$ = 4 f.u., while increasing progressively away from the interface, saturating at ≈ +0.58 $\mu_B$/Ti in the central and outer LTO layers. This inverted spatial magnetic profile demonstrates that the ferromagnetic ordering in the $KO/TiO_2$-terminated system is not interface-driven but rather of interior character, emerging predominantly in the LTO layers away from the KTO substrate – in direct contrast to the interfacial-driven ferromagnetic ordering established for the $TaO_2/LaO$ termination.

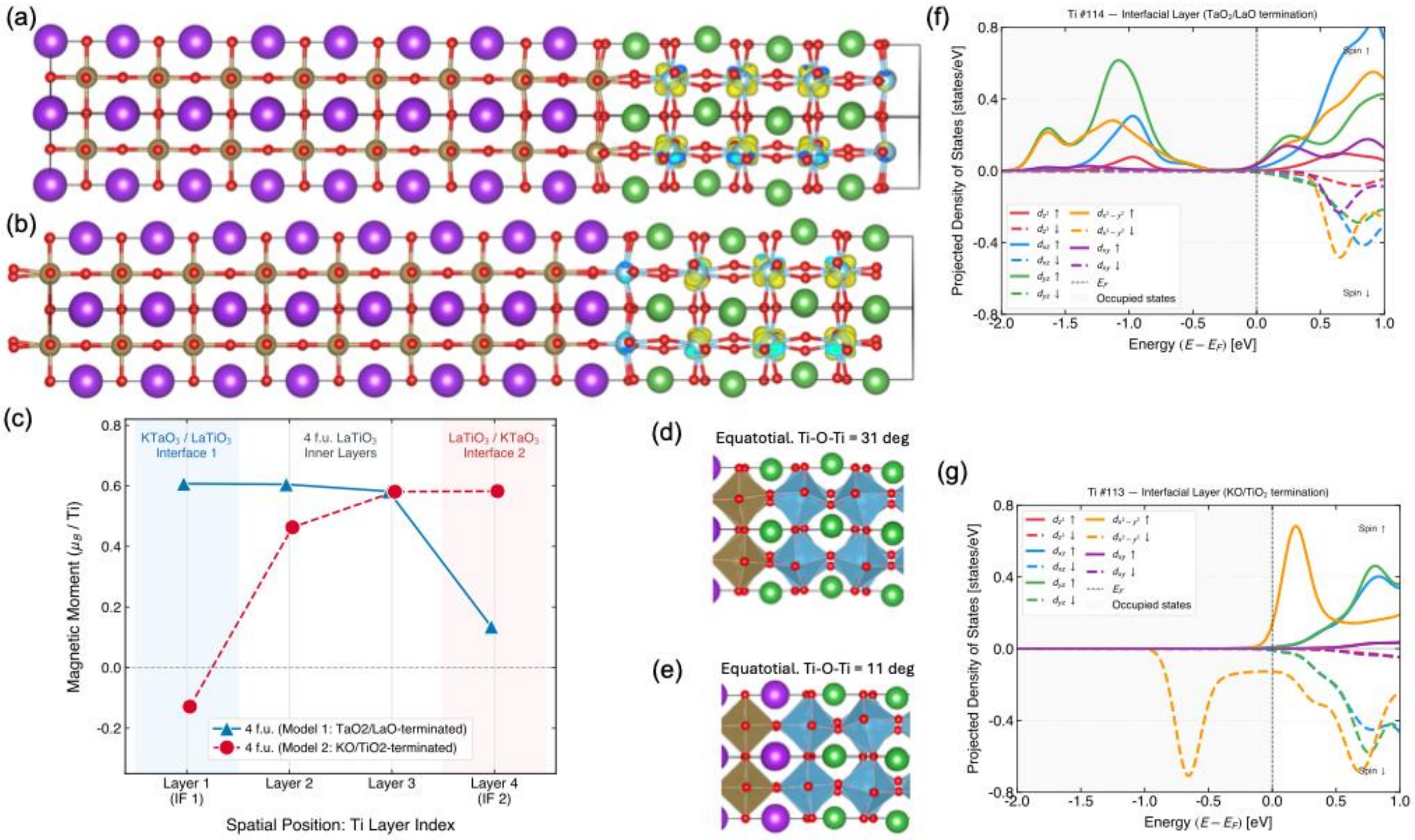

Figure 5. Spin density isosurfaces superimposed on the relaxed atomic structure of the (a) $TaO_2$/LaO-terminated and (b) KO/$TiO_2$-terminated $KTaO_3$/$LaTiO_3$ heterostructure ($t_{LTO}$ = 4 f.u.), rendered at an isovalue of $\pm 0.0132$ $e/Å^3$, where yellow and light blue isosurfaces represent majority (spin-up) and minority (spin-down) spin density contributions, respectively. (c) Layer-resolved spatial magnetic moment profile of the $TaO_2$/LaO- and KO/$TiO_2$-terminated $KTaO_3$/$LaTiO_3$ (4 f.u.) heterointerfaces, plotted as a function of Ti layer index along the stacking direction. (d, e) Polyhedral model of the relaxed interfacial geometry illustrating the equatorial Ti–O–Ti bond angle at the (d) $TaO_2$/LaO-terminated and (e) KO/$TiO_2$-terminated $KTaO_3$/$LaTiO_3$ (4 f.u.) heterointerface. (f, g) Orbital-resolved spin-polarized projected density of states (PDOS) of the Ti 3d manifold at the interfacial Ti site of the (f) $TaO_2$/LaO-terminated and (g) KO/$TiO_2$-terminated $KTaO_3$/$LaTiO_3$ (4 f.u.) heterointerface.

The spatial spin density isosurfaces superimposed on the crystal structure of the KTO/LTO heterostructure ($t_{LTO}$ = 4 f.u.) for the $TaO_2$/LaO and KO/$TiO_2$ terminations are presented in Fig. 5a and Fig. 5b, respectively, where yellow and blue isosurfaces represent majority (spin-up) and minority (spin-down) spin density contributions.

In the $TaO_2$/LaO-terminated system (Fig. 5a), the spin density isosurfaces are maximally concentrated at the interfacial Ti layer (Layer 1), where both spin-up and spin-down components are present – with the spin-up channel clearly dominating – and decay progressively moving into the LTO interior. This spatial profile directly confirms the interface-driven character of the ferromagnetic spin ordering in the $TaO_2$/LaO-terminated KTO/LTO heterointerface, consistent with the layer-resolved magnetic moment presented in Fig. 5c.

In stark contrast, the KO/$TiO_2$-terminated system (Fig. 5b) exhibits a fundamentally inverted spin density profile: the interfacial Ti layer (Layer 1) is dominated by a single spin-down component, with negligible spin-up contribution, while the spin-up density grows progressively and becomes dominant in the interior LTO layers away from the interface. This inverted spatial distribution of the spin density demonstrates that the ferromagnetic spin ordering in the KO/$TiO_2$-terminated system is not interface-driven but rather emerges and strengthens in the interior LTO layers as a consequence of the progressive recovery of the Ti 3*d* exchange interaction away from the disruptive $KO/TiO_2$ interfacial boundary condition –as further corroborated by the layer-resolved magnetic moment profile in Fig. 5c.

The contrasting spin density profiles of the two terminations are directly correlated with their distinct interfacial structural configurations, as illustrated by the polyhedral models in Fig. 5d and Fig. 5e. The equatorial Ti–O–Ti bond angle in the $TaO_2/LaO$-terminated system (Fig. 5d) exhibits a significantly larger tilt of $\approx 31°$ from the ideal 180° – reflecting a stronger octahedral distortion at the interface – compared to the markedly reduced tilt of $\approx 11°$ in the $KO/TiO_2$-terminated system (Fig. 5e). This termination-dependent difference in the Ti–O–Ti bond angle directly modulates the Ti 3d – O 2p orbital overlap and the local crystal field environment at the interfacial Ti site, establishing a quantitative structure–spin density correlation between the interfacial octahedral distortion and the spatial character of the ferromagnetic ordering at the KTO/LTO heterointerface.

To further elucidate the microscopic origin of the ferromagnetic spin ordering at the two distinct KTO/LTO interfacial terminations, the orbital-resolved Ti 3d PDOS at the interfacial Ti site was computed for both the $TaO_2/LaO$- and $KO/TiO_2$-terminated KTO/LTO (4 f.u.) heterointerfaces, as presented in Fig. 5f and Fig. 5g, respectively.

In the $TaO_2/LaO$-terminated interface (Fig. 5f), the occupied spectral weight below $E_F$ is predominantly concentrated in the $t_{2g}$ manifold, with the $d_{yz}$ orbital carrying the dominant spin-up contribution –exhibiting a pronounced peak at $E - E_F \approx -1.0$ eV –followed by secondary contributions from the $d_{xz}$ and $d_{x^2-y^2}$ orbitals. The spin-down components of all orbitals are essentially absent in the occupied region, confirming a near-complete spin-up polarization of the interfacial Ti 3d states. The dominance of the $d_{yz}$ orbital –which has finite orbital overlap along both the in-plane and out-of-plane directions with respect to the interface –indicates that the ferromagnetic exchange interaction at the $TaO_2/LaO$ interface has both in-plane and out-of-plane spatial components, mediated through the $\pi$-type Ti 3d – O 2p orbital overlap within the $t_{2g}$ channel. This is directly consistent with the large Ti–O–Ti tilt angle of $\approx 31°$ at the $TaO_2/LaO$ terminated interface (see Fig. 5d), which strongly modifies the $d_{yz}$–O 2p $\pi$ overlap and results in the ferromagnetic exchange interaction driven by the interfacial Ti 3d – O 2p orbital overlap within the $t_{2g}$ channel.

On the other hand, the $KO/TiO_2$-terminated interface (Fig. 5g) exhibits a fundamentally different orbital character: the occupied spectral weight below $E_F$ is entirely dominated by the spin-down $d_{x^2-y^2}$ orbital, an $e_g$ state, with a large negative peak at $E - E_F \approx -0.7$ eV, while all spin-up orbital components are essentially absent from the occupied region. The $d_{x^2-y^2}$ orbital has lobes directed along the in-plane x and y- crystallographic axes –pointing directly toward the in-plane oxygen atoms of the $TiO_6$ octahedron –indicating that the ferromagnetic exchange interaction at the $KO/TiO_2$ interface is purely in-plane in character, mediated through the $\sigma$-type Ti 3d –O 2p orbital overlap within the $e_g$ channel. The complete reversal of both the orbital symmetry (from $t_{2g}$ to $e_g$) and the spin character (from spin-up to spin-down) of the dominant occupied Ti 3d states between the two terminations demonstrates that the interfacial termination acts as a decisive crystal field tuning parameter, selectively activating distinct orbital channels and spin configurations at the KTO/LTO heterointerface. These findings of the distnict behavior of magnetic ordering at the interfacial Ti-3d layer and that its response is dependant on the termination type clearly confirms the intrinsic interface -induced ferromagentic ordering in the $TaO_2/LaO$- terminated KTO/LTO 2DEG.

Further understanding of the role of interfacial termination in governing the electronic and magnetic properties of the KTO/LTO heterointerface is of central importance to this work. In the ultrathin LTO film regime, scanning tunneling microscopy (STM) constitutes a particularly powerful experimental probe for resolving the termination-dependent spatial and orbital character of the interfacial electronic states. To provide experimentally accessible predictions and to further corroborate the orbital-resolved PDOS analysis, simulated STM images were computed within the Tersoff-Hamann approximation for both sample bias polarities [33,34]: negative bias (sample bias = −1.0 eV) probing the occupied states below Fermi level $E_F$, and positive bias (sample bias = +1.0 eV) probing the unoccupied states above $E_F$. Fig. 6 presents the simulated 2D real-space STM maps and the corresponding 1D tunneling electron density profiles along the c-axis for the KTO/LTO (4 f.u.) heterostructure for both termination cases: the $TaO_2$/LaO-terminated interface (Fig. 6a, 6b) and the KO/$TiO_2$-terminated interface (Fig. 6c, 6d). The local tunneling electron density profile extracted from the simulated STM calculation of the $TaO_2$/LaO-terminated KTO/LTO (4 f.u.) heterointerface at a sample bias of −1 eV – probing the occupied states below $E_F$ – reveals a sharp and pronounced peak at the interfacial boundary ($z \approx 32$ Å), as presented in Fig. 6a. This sharp onset of tunneling density precisely at the $TaO_2$/LaO interface boundary, combined with the complete absence of tunneling density in the KTO substrate region, constitutes direct evidence for the emergence of an interface-localized metallic state. The tunneling density decays progressively moving into the LTO interior, further confirming the interface-driven character of the occupied electronic states at the $TaO_2$/LaO-terminated KTO/LTO heterointerface and represents a formation of 2DEG at this terminated inetrface [4,8].

The 2D real-space STM map at −1 eV (inset to Fig. 6a) displays a characteristic diagonal-lobe pattern – a direct spatial fingerprint of the $d_{yz}$ orbital within the $t_{2g}$ manifold – in excellent agreement with the orbital-resolved PDOS analysis shown Fig. 5f, which identified $d_{yz}$ as the dominant occupied spin-up orbital at this interface.

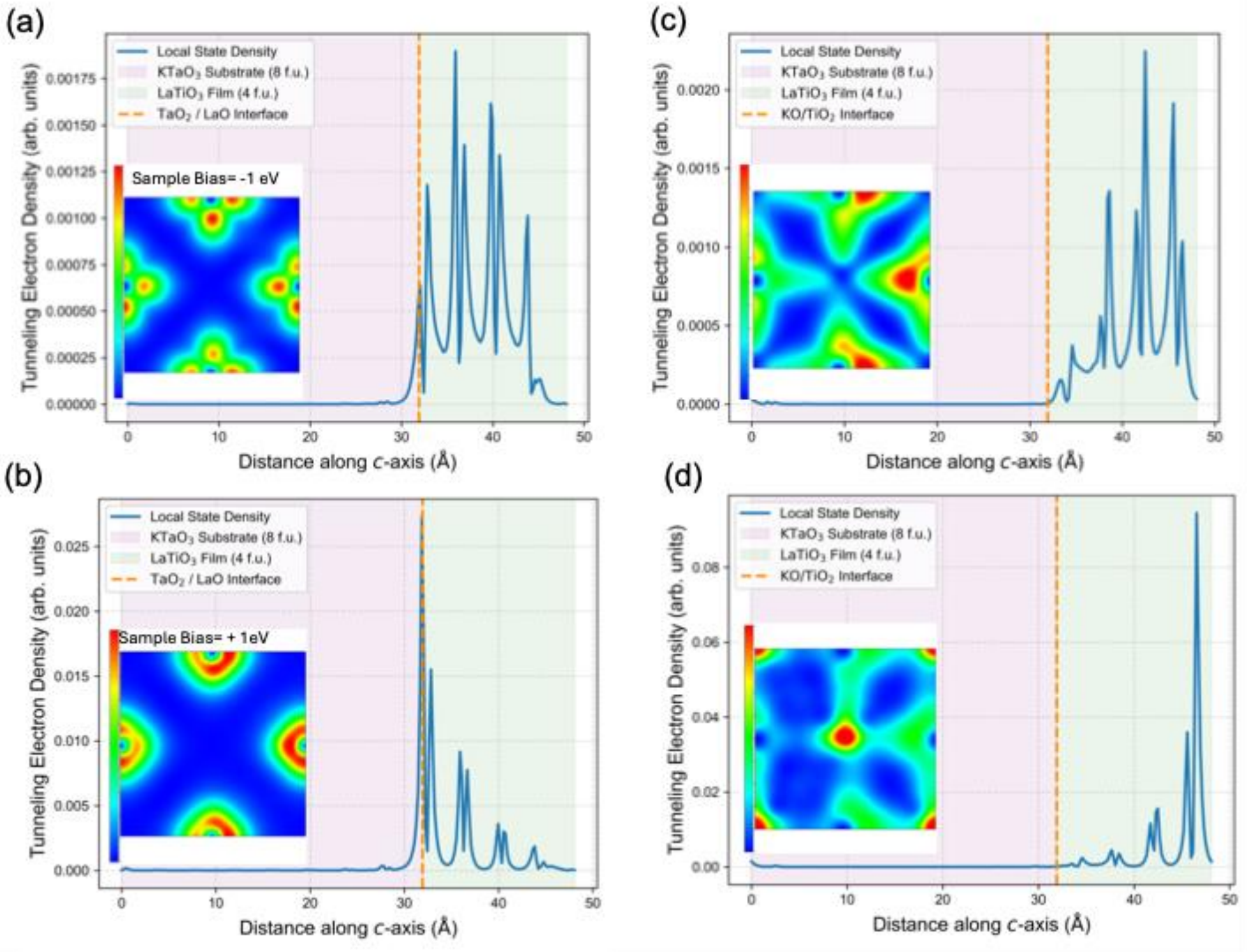

Figure 6. Simulated scanning tunneling microscopy (STM) results for the $KTaO_3/LaTiO_3$ (4 f.u.) heterostructure computed within the Tersoff-Hamann approximation. (a, b) Planar-averaged tunneling electron density profile along the c-axis for the $TaO_2$/LaO-terminated interface at sample bias voltages of (a) −1 eV, probing the occupied states below $E_F$, and (b) +1 eV, probing the unoccupied states above $E_F$. (c, d) Corresponding tunneling electron density profile for the KO/$TiO_2$-terminated interface at sample bias voltages of (c) −1 eV and (d) +1 eV. The pink and green shaded regions denote the $KTaO_3$ substrate (8 f.u.) and $LaTiO_3$ film (4 f.u.), respectively, and the orange dashed line marks the interfacial boundary. The insets present the corresponding simulated 2D real-space tunneling electron density maps at each bias voltage, revealing the termination-dependent real-space orbital character of the interfacial electronic states.

The unoccupied states of the same termination, probed at a sample bias of +1 eV (Fig. 6b), exhibit a similarly sharp and intense tunneling density peak at the interface boundary ($z \approx 32$ Å), with a maximum tunneling density of $\approx 0.016$ arb. units – approximately 8.6 times larger than the occupied state tunneling density at −1 eV ($\approx 0.00185$ arb. units) – reflecting the substantially larger unoccupied spectral weight above $E_F$ consistent with the PDOS analysis. The 2D real-space STM map at +1 eV (inset to Fig. 6b) retains the same diagonal-lobe pattern observed at −1 eV, confirming that both occupied and unoccupied states at the $TaO_2$/LaO interface share the same $t_{2g}$ orbital character, with the unoccupied states exhibiting a more intense spatial distribution consistent with the larger spectral weight above $E_F$.

However, the occupied states of the KO/$TiO_2$-terminated KTO/LTO heterointerface, probed at a sample bias of −1 eV (see Fig. 6c), exhibit a fundamentally different tunneling density profile: the tunneling density is essentially zero at both the KTO substrate region and the interfacial boundary ($z \approx 32$ Å), then increases progressively moving into the LTO interior – reaching its maximum at $z \approx 43$–$45$ Å, deep within the LTO film. This spatial profile directly confirms that the occupied electronic states in the KO/$TiO_2$-terminated system are not interface-localized but rather emerge and strengthen in the interior LTO layers, consistent with the interior-driven character of the ferromagnetic ordering established from the layer-resolved magnetic moment analysis. The 2D real-space STM map at −1 eV (inset to Fig. 6c) displays a distinctly different orbital pattern – characterized by axial lobes directed along the x and y crystallographic axes – a direct spatial fingerprint of the $d_x{}^2\text{-}_y{}^2$ orbital within the $e_g$ manifold, in excellent agreement with the orbital-resolved PDOS analysis of Fig. 5g, which identified spin-down $d_x{}^2\text{-}_y{}^2$ as the dominant occupied orbital at the $KO/TiO_2$ interface.

The unoccupied states of the $KO/TiO_2$-terminated interface, probed at +1 eV (Fig. 6d), exhibit a similar interior-driven spatial profile, with the tunneling density increasing progressively into the LTO interior and reaching a maximum of ≈ 0.085 arb. units at z ≈ 45–47 Å. This maximum is approximately 37 times larger than the occupied state tunneling density at −1 eV (≈ 0.0023 arb. units) – a substantially larger occupied-to-unoccupied asymmetry ratio compared to the $TaO_2/LaO$ termination (≈ 8.6x) which agrees with the corresponding PDOS findings (Fig. 1 and Fig. 4) – directly reflecting the near half-metallic character of the $KO/TiO_2$ interface, in which the occupied Ti 3d states carry negligible spectral weight while the unoccupied states above $E_F$ are strongly developed. The 2D real-space STM map at +1 eV (inset to Fig. 6d) reveals a more complex orbital pattern compared to the −1 eV map, with contributions from both axial and diagonal lobes – reflecting the multi-orbital character of the unoccupied states above $E_F$ at this termination, where both $e_g$ and $t_{2g}$ channels contribute to the tunneling density as evidenced by the orbital-resolved PDOS analysis shown in Fig. 5g.

## CONCLUSIONS

In summary, the present first-principles calculations demonstrate that the ferromagnetic ordering at the $TaO_2/LaO$-terminated $KTaO_3/LaTiO_3$ heterointerface is of intrinsic interfacial origin — evidenced by the spatial concentration of the magnetic moment at the interfacial Ti layer and its progressive decay into the $LaTiO_3$ interior — with the occupied Ti 3d spectral weight predominantly carried by the spin-up $d_{yz}$ orbital within the $t_{2g}$ manifold, reflecting ferromagnetic exchange interactions of both in-plane and out-of-plane character. The thickness-dependent analysis further establishes that the interfacial magnetic moment saturates at $t_{LTO}$ = 2 f.u., governed by a quantitative structure-magnetism relationship in which the thickness-dependent $TiO_6$ octahedral reconstruction controls the Ti 3d on-site charge occupation and exchange splitting — as directly evidenced by the Löwdin charge analysis. Remarkably, switching the interfacial termination to $KO/TiO_2$ drives a complete reversal of both the spatial character and orbital symmetry of the ferromagnetic ordering: the magnetic moment migrates from the interface to the interior $LaTiO_3$ layers, the dominant occupied orbital switches from $t_{2g}$ ($d_{yz}$, spin-up) to $e_g$ ($d_{x2-y2}$, spin-down) — reflecting a purely in-plane exchange character — and the occupied Ti 3d states develop a strongly spin-down dominated spectral weight with an integrated spin polarization of $P_{occ} \approx -88.4\%$, while the spin polarization at $E_F$ reduces to a nearly vanishing value of $P(E_F) \approx +1.3\%$, indicating that both spin channels contribute approximately equally to the interfacial conducting states at this termination. Correspondingly, the electronic conduction character switches from interface-localized 2DEG behavior in the $TaO_2/LaO$-terminated system to interior-driven conduction in the $KO/TiO_2$-terminated system, as directly confirmed by simulated scanning tunneling microscopy images computed within the Tersoff-Hamann approximation. Taken together, these findings provide microscopic insight into the origin of the emergent ferromagnetic ground state at the (100)-oriented $KTaO_3/LaTiO_3$ heterointerface and establish interfacial termination as a decisive atomic-scale control parameter for engineering the spatial distribution, orbital symmetry, and spin polarization of ferromagnetic ordering at $KTaO_3$-based oxide heterointerfaces. Our results further suggest that termination-controlled switching between interface-localized and interior-driven ferromagnetic ordering can be experimentally accessible through systematic variation of the $KTaO_3$ substrate surface pretreatment and $LaTiO_3$ film growth conditions — opening new avenues toward the design of termination-engineered spintronic devices based on $KTaO_3/LaTiO_3$ heterostructures.

## ACKNOWLEDGMENTS

The author gratefully thanks the Bibliotheca Alexandrina (BA) for the provided computational resources through the high- performance supercomputing cluster facility (BA- HPC). M.I.S.M. thanks the support provided by the Egyptian ministry of higher education and scientific research. M.I.S.M. also extends sincere thanks to M. Salim and H. Hashim for their support, M.I.S.M. thanks Mirna Halawa for the insightful discussions of some of the results and for the valuable support.

## AUTHOR CONTRIBUTIONS

M.M. conceived and directed the research project, designed the heterostructure models, performed all first-principles DFT+U calculations, analyzed the results, and wrote the manuscript.